\def\ttitle{Readout for a guided atom interferometer in an optical cavity}
\def\kkeywords{
  atom interferometry,
  optical cavity,
  quantum sensor,
  accelerometer
}

\documentclass[%
reprint,
superscriptaddress,
frontmatterverbose, 
 amsmath,amssymb,
 aps,
pra,
]{revtex4-2}
\usepackage{shortcuts}
\usepackage{xcolor}
\usepackage{graphicx}% Include figure files
\usepackage{dcolumn}% Align table columns on decimal point
\usepackage{bm}% bold math
\usepackage{siunitx}

\usepackage[pdfpagelabels=true]{hyperref}
\usepackage{hypernat}
\usepackage[nolist]{acronym}
\usepackage{fancyhdr}
\usepackage{xspace}

\usepackage{lineno}
\setboolean{showcomment}{false} % true: show comments; false: hide comments
\hypersetup{
    naturalnames=true,
    colorlinks=true,
    linkcolor=blue,
    pdfpagemode=UseNone,
    pdfstartview=FitH,
    pdftitle={\ttitle},
    pdfauthor=Air Force Research Laboratory,
    pdfsubject={In-situ interferometry in an optical cavity},
    pdfkeywords={\kkeywords},
}

\newcolumntype{L}[1]{>{\raggedright\let\newline\\\arraybackslash}m{#1}}
\newcolumntype{C}[1]{>{\centering\let\newline\\\arraybackslash}m{#1}}
\newcolumntype{R}[1]{>{\raggedleft\let\newline\\\arraybackslash}m{#1}}

\newcommand{\distA}[1]{%
  Approved for public release; distribution is unlimited.  Public Affairs %
  release approval %
  #1.
}

\begin{document}

\newcommand{\wlsingle}{\ensuremath{\lambda_0}\xspace}
\newcommand{\wldouble}{\ensuremath{\lambda_\mathrm{split}}\xspace}
\newcommand{\keff}{\ensuremath{k_\mathrm{eff}}\xspace}
\newcommand{\kbragg}{\ensuremath{k_\mathrm{Bragg}}\xspace}
\def\rb{\ensuremath{^{87}\mathrm{Rb}}\xspace}
\newcommand{\wf}{\ensuremath{\psi_w(\vec{x}, \delta)}\xspace}
\newcommand{\emode}{\ensuremath{\Xi(\vec{x})}\xspace}
\newcommand{\Neff}{\ensuremath{N_\mathrm{eff}}\xspace}
\newcommand{\sigphase}{\ensuremath{\theta}\xspace}
\newcommand{\gouy}{\ensuremath{\phi_\mathrm{g}}}
\newcommand{\phisphere}[1]{\ensuremath{\phi_\mathrm{s}(#1)}\xspace}
\newcommand{\tsplit}{\ensuremath{T}\xspace}
\newcommand{\Wtilde}[2]{\ensuremath{\stackrel{\sim}{\smash{#1}\rule{0pt}{#2}}}\xspace}
\newcommand{\zRt}{\Wtilde{z_R}{0.6ex}}
\newcommand{\cliploss}{\ensuremath{\mathcal{L}_\mathrm{cl}}\xspace}

%\preprint{APS/123-QED}

\title{\ttitle}% Force line breaks with \\

\author{Stephen F. Taylor}
\affiliation{National Research Council, National Academies of the Sciences}
\author{Spencer E. Olson}
\affiliation{%
Air Force Research Laboratory, Space Vehicles Directorate, Kirtland Air Force Base, NM
}%

\date{\today}

\begin{abstract}
We propose a technique for readout of a guided atom interferometer with an
integrated optical cavity. Two counterpropagating, overlapping \aclp{BEC} create
a density modulation determined by the relative momentum and phase of the two
gasses. The distribution of these atoms creates a variable shift in the
resonance frequency of the optical cavity. The magnitude of this shift is
determined by the overlap of the atomic wavefunction modulation with the cavity
mode, allowing readout of an interferometer phase. Here we examine the prospect
of using this effect for compact, high-sensitivity readout of an atom
interferometer. Analytic results and numerical simulations of the Gross
Pitaevskii equation suggest this technique can achieve single-shot sensitivities
of \SI{3.2}{\nano g} when used to measure accelerations.
\end{abstract}

\maketitle \thispagestyle{fancy}

\acresetall

\begin{acronym}
  \acro{BEC}{Bose-Einstein condensate}
  \acro{FFPC}{fiber Fabry-P\'erot cavity}
  \acrodefplural{FFPC}{fiber Fabry-P\'erot cavities}
  \acro{ROC}{radius of curvature}
  \acro{GPE}{Gross-Pitaevskii equation}
\end{acronym}

%\tableofcontents

\section{Introduction}
\label{sec:intro}

Matter-wave interferometers are an emerging platform for precision sensing. Just
as light-wave interferometers can precisely measure optical path difference from
the phase difference between two beams of light, atom interferometers provide a
precise measurement of the action difference between two overlapping atomic
gasses from their quantum phase. When properly engineered, this can yield a
high-sensitivity measurement of gravitational fields~\cite{kasevich1991,
fixler2007} and inertial forces, as well as expanding gravitational wave and
dark matter detection capabilities~\cite{abe2021, badurina2020}.

Like all cold-atom-based detectors, atom interferometers are generally limited
by both size and cycle time. In addition to laboratory-sized setups of lasers
and other equipment, free-falling atom interferometers require large vacuum
chambers to enable long interrogation times and high sensitivity. In extreme
cases, such chambers can reach 10~m in size~\cite{dickerson2013}. The vacuum
chamber size can be vastly reduced by supporting the atoms against
gravity~\cite{schumm2005}, but great care must be taken that such support does
not introduce unwanted phase shifts in the interferometric signal. In cycle
time, these experiments are limited by the long process of trapping and cooling
atoms. In the extreme case of producing a \ac{BEC}, atomic cooling can take many
seconds. Setups optimized for the task can produce smaller \acp{BEC} in less
than a second~\cite{stellmer2013, hu2017}, but these have not been integrated
with an atom interferometer. In all cases, the atoms are lost after a single
interferometry sequence, and the entire cooling process must be repeated for
each measurement.

Here we propose a new technique for readout of an atom interferometer utilizing
an optical cavity. Atoms are confined in a one-dimensional waveguide for the
entire interferometry sequence, and the interferometer phase is measured
via a shift in the cavity resonance frequency. In contrast to
the traditional approach of dropping atoms and imaging them with resonant light,
this technique opens a path towards recapture and reuse of the interferometer
atoms, including non-demolition measurements~\cite{greve:2022:eem},
thereby dramatically improving cycle times. Keeping the atoms trapped in a waveguide
additionally reduces the size of vacuum chamber required for interference,
improving interrogation times while reducing the experimental
footprint~\cite{chai:2026:ctm}.
Combined, these effects could lead to improved sensitivity for atom
interferometers, without the need for continually-growing vacuum chambers.

For concreteness, this work will assume the D2 transition of \rb is used. The
atoms are assumed to be held in a 1D waveguide integrated with an optical
cavity aligned along the waveguide axis.
Micro-machined optical fibers~\cite{colombe2007, hunger2010, heine2010} could
represent a compatible configuration for such an optical cavity. Numerical values
presented will reflect these choices, though the methods and derived analytic
formulae are equally valid for other atomic species or cavity geometries. Care
must be taken, however, that any choice of cavity satisfies the assumptions laid
out in the following sections. In particular, conditions such as strong
atom-cavity coupling may be difficult to achieve with a large cavity. The
waveguide trap is assumed to be ideal, with a harmonic trap in the transverse
direction and a flat potential along the cavity axis. This trap could be either
magnetic, e.g. from an atom chip~\cite{reichel2011} tuned for a flat
longitudinal potential~\cite{stickney2017}, or an optical
guide~\cite{mcdonald2013, cox2016, nelson2020}. The basic results of this work
are independent of the nature of the waveguide, though either choice will
present a variety of experimental challenges.

The paper is organized as follows. In Sec.~\ref{sec:overview} we give an
overview of the measurement setup and basic concepts. An analytic form of the
expected sensitivity of this configuration is given in Sec.~\ref{sec:analytics},
and optimization of the sensitivity is discussed in
Sec.~\ref{sec:sens_optimization}. Numerical methods used to verify the analytic
theory are described in Sec.~\ref{sec:methods}. Results of the numerical
simulations are presented in Sec.~\ref{sec:results} before concluding in
Sec.~\ref{sec:conclusion}.

\section{Overview}
\label{sec:overview}

\begin{figure}
\includegraphics[width=0.47\textwidth]{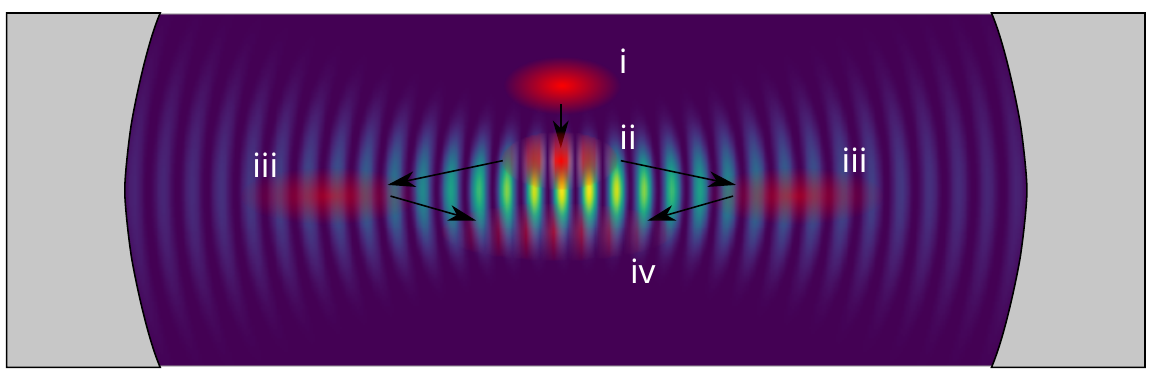}
\caption[Diagram of a guided interferometer integrated on an atom chip.]{
  \label{fig:setup}
  Diagram of a guided interferometer integrated on an atom chip (not to scale).
  A \ac{BEC} (red) is placed within a Fabry-Perot cavity (two mirrors, gray).
  Cavity mode is represented by background color scale. The initial \ac{BEC} (i)
  is split into a superposition of two momenta $\pm \hbar \keff $ with a Bragg
  sequence (ii). The split atoms are allowed to propagate for some time (iii)
  before being reflected with another Bragg sequence. When the two packets
  recombine, the resulting gas is modulated in density with period equal to the
  cavity wavelength (iv). A relative phase between the atom modulation and
  cavity mode (shown phase of \SI{90}{\degree}) can be read out by measuring the
  cavity resonance frequency. Atoms are held in the center of the cavity during
  the entire sequence. Vertical displacements for the atom clouds represent
  changes in time.
}
\end{figure}

Our technique performs atom interferometry within an optical cavity, with the
atoms supported against gravity by a waveguide trap.
The sequence of operations, depicted in Fig.~\ref{fig:setup}, is analogous to
the standard $\pi/2 - \pi - \pi/2$ interferometry sequence used
elsewhere~\cite{kasevich1991}.  A \ac{BEC} is first split into two
counterpropagating packets by a Bragg pulse. The wave packets are then allowed
to evolve for some time \tsplit before being reflected by a second Bragg pulse.
After another time \tsplit, the atom wave packets overlap in the center of the
cavity. Dissimilar to a standard $\pi/2 - \pi - \pi/2$ interferometry protcol,
a final recombination pulse is not applied and time-of-flight imaging is not
performed.  Instead, we use the optical cavity to read out the phase of the atom
interferometer, as described below.

The resonant frequency of a cavity mode is shifted when atoms are placed in the
cavity, with a magnitude that depends on the position of the atoms relative to
the intensity profile of the cavity mode~\cite{boca2004, brennecke2007,
ray2013, niederriter:2020:cpr}. A maximal frequency shift is obtained when all atoms are near the peak
intensity of the cavity mode. In contrast, the cavity resonance is minimally
affected if all atoms are near nodes of the mode field. The cavity resonance
thus contains information about the spatial distribution of the atomic
wavefunction. It is this effect we use to read out the interferometer phase.

The effect is described mathematically as follows. In the presence of atoms,
each cavity resonance is split into two peaks. In the limit of strong
atom-cavity coupling, a cavity mode that is initially resonant with the atomic
transition will be shifted by a frequency~\cite{sanchez:1983:tse,
niederriter:2020:cpr}
\begin{align}
\Delta = g \sqrt{\Neff} ,
        %\frac{1}{2} \left( \Delta_c \pm \sqrt{\Delta_c^2+4 \Neff g^2} \right) ,
\label{eq:vrs}
\end{align}
where $g$ represents the atom-cavity coupling strength, and is set entirely by
the cavity geometry. \Neff is the effective atom number within the cavity,
given by an overlap integral of the atomic wavefunction $\psi$ with the
dimensionless cavity field mode $\Xi$:
\begin{align}
\Neff = \int dx^3 | \psi(\vec{x}) |^2 \Xi(\vec{x})^2 .
\label{eq:N_eff}
\end{align}
Throughout this paper, we use the convention that $\Xi$ is normalized to a
maximum value of 1. To lowest order, the cavity probe field can be approximated by a
sinusoid with a wavevector $k = 2 \pi / \wlsingle$, where \wlsingle is the
light wavelength: $\Xi = \cos k z$. The atomic wavefunction consists of two
counter-propagating wave packets, each moving with momentum $\pm \hbar \keff$.
Here $\keff = 2 \kbragg$ is a two-photon wavevector at twice the Bragg
laser wavevector, \kbragg. The total wavefunction will then be
modulated at a frequency given by the momentum: $\psi(z) \propto \cos (\keff z +
\sigphase)$, where \sigphase is the interferometer phase.

\begin{figure}
\includegraphics[width=\columnwidth]{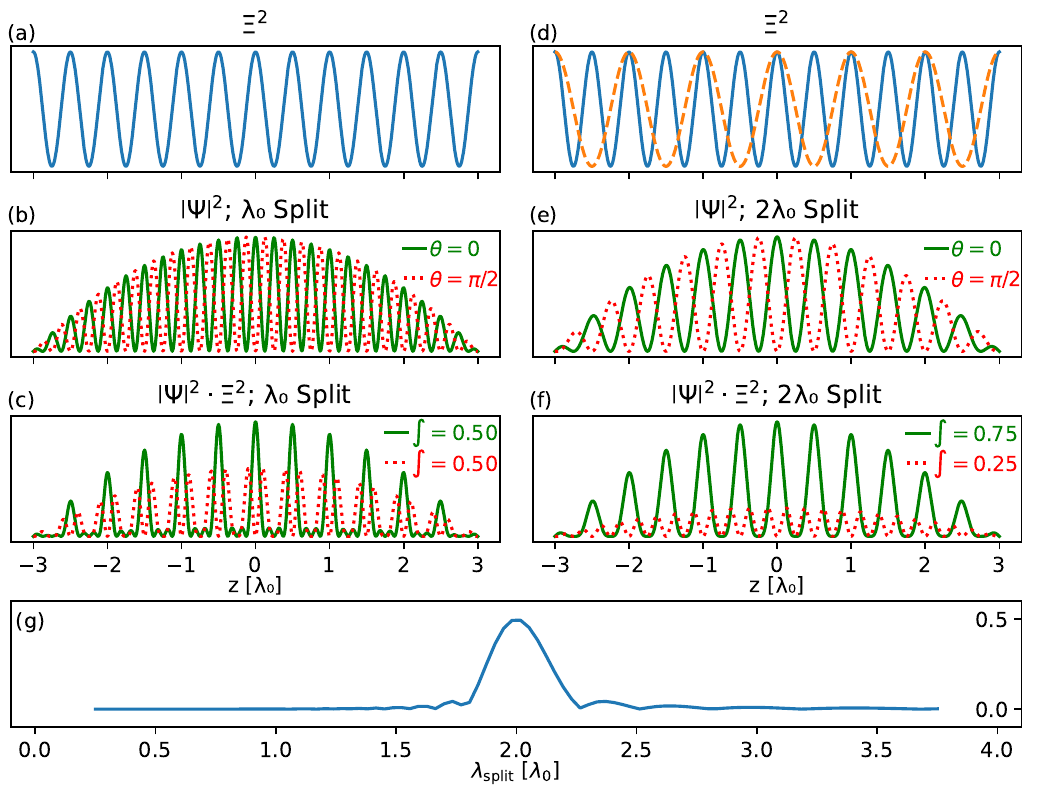}
\vspace{-2.5em}
\caption[Demonstration of need to perform Bragg splitting at $2\times$
  wavelength of the cavity resonance]{
  \label{fig:splitting}
  Simple demonstration of the necessity to perform Bragg splitting at twice the
  wavelength of the cavity resonance that is used to probe the wave-function
  interference.
    (a,d) Representation of the optical intensity in the cavity near
    the atom cloud, where the blue solid line represents the probe and the
    optional orange dashed line represents the optical mode used for Bragg
    splitting.
    (b,e) Representation of atomic density after Bragg splitting with
    the red dashed line having an arbitrary phase shift of $\pi/2$.
    (c,f) Overlap integrand between the atomic and optical densities.
    (a-c) Splitting and probe both done done at a common wavelength
    [\wlsingle].
    (d-f) Splitting done at twice [$2\wlsingle$] the probe wavelength
    [\wlsingle].
    (g) Contrast of overlap integral versus \wldouble.
}
\vspace{-1em}
\end{figure}

Fig.~\ref{fig:splitting} shows the impact of \kbragg on the
integral in \eqref{eq:N_eff}.  Two particular cases are highlighted: In
Fig.~\ref{fig:splitting}(a-c) atoms are split by the primary cavity mode $\Xi$,
and in Fig.~\ref{fig:splitting}(d-e) atoms are split by an auxiliary optical
field with a wavelength twice the primary cavity mode $\Xi$.
For the first case, where Fig.~\ref{fig:splitting}(c) plots the integrand to
\eqref{eq:N_eff}, evaluating \eqref{eq:N_eff} reduces to an average value that
is independent of \sigphase (50\% as shown by the inset text).  Thus, splitting
by the same wavelength as $\Xi$ is useless for measuring the interferometer
phase \sigphase.  For the second case, where $k = \keff$ and
Fig.~\ref{fig:splitting}(f) plots the integrand to \eqref{eq:N_eff}, the atomic
density is modulated at exactly the same wavelength as the cavity mode field
$\Xi$.  The effective atom number \Neff will then depend critically on the
interferometer phase \sigphase.  If $\sigphase=n\pi$, for some integer $n$, the
atoms are modulated in phase with the cavity mode, and \Neff will achieve a
maximum. In contrast, when $\sigphase=(n+1/2)\pi$, the atoms are modulated in
quadrature to the cavity mode, and \Neff will reach a minimum.
Fig.~\ref{fig:splitting}(g) depicts the interferometer contrast
available as a function of the Bragg laser wavelength (in units of the
primary cavity mode $\Xi$ wavelength \wlsingle).  As shown, there is a somewhat
broad peak where the interferometer contrast is non-negligible, but certainly
peaked at $\wldouble = 2 \wlsingle$.  Furthermore,
Fig.~\ref{fig:splitting}(g) shows the interferometer contrast is negligible as
\wldouble departs from the optimum.

It is important to consider some physical implications of the condition
$k = \keff$.  Because the cavity wavelength \wlsingle must
be tuned close to resonance with an atomic transition, this requires the Bragg
sequence to use light that is approximately twice the wavelength of the atomic
transition. Such far-detuned light needs significantly higher power to
successfully split a \ac{BEC}, but this should be possible with a sufficiently
powerful laser. Moreover, if the Bragg splitting light is also resonant with the
cavity, cavity enhancement of the resulting intensity will reduce power
requirements to modest values~\cite{hamilton:2015:aio}.

\section{Sensitivity}
\label{sec:analytics}

We now seek to analyze the expected sensitivity of an atom interferometer with
cavity readout. For simplicity, we will approximate the cavity mode as a simple
sine wave. This corresponds to an assumption that the Rayleigh range of the
cavity is large compared to the size of the atomic gas, and gives a solution
that is correct to lowest order in the ratio of these quantities. An analytic
solution accounting for the full Gaussian fundamental mode form is presented in
Appendix~\ref{apx:analytics_full}.

We now seek to analyze the signal of the interferometer, given by
\eqref{eq:vrs}. The peak atom-cavity coupling strength $g$ is given
by~\cite{sanchez:1983:tse, kimble:1998:sis}
\begin{align}
g = d_{1,2} \sqrt{\frac{k c}{2 \epsilon_0 \hbar V}} ,
\label{eq:g}
\end{align}
with $d_{1,2}$ the dipole matrix element for the atomic transition and $V$ the
cavity field mode volume. The most complicated portion of \eqref{eq:vrs} comes
from the effective atom number, \eqref{eq:N_eff}. To facilitate evaluation of
this equation, we turn to a number of approximations. First, we reduce the
integral to one dimension ($\hat{z}$, parallel to the cavity axis), assuming the
atomic density distribution is small in the transverse directions. We write the
atomic wavefunction as the product of a fast-oscillating term with wavevector
\keff multiplied by a slowly-varying envelope, $f_w(z)$:
\begin{align}
\psi(z) = \sqrt{2} f_w(z) \cos{(\keff z + \sigphase)} .
\label{eq:wf_simple}
\end{align}
Here \sigphase is the interferometer phase. The envelope $f_w(z)$ is assumed
to be normalized to the total atom number $N$, and subscript $w$ denotes a
characteristic length scale for the wavefunction, e.g. the Thomas-Fermi radius.
The precise form of $f_w(z)$ is not needed if we assume that the length scale
$w$ is large compared to the wavevector \keff, i.e. $ w \gg 2\pi/\keff$. The
extra factor of $\sqrt{2}$ in \eqref{eq:wf_simple} maintains the
normalization of $\psi(z)$ when $f_w(z)$ is multiplied by a cosine.

The cavity mode is most properly described by a Hermite-Gaussian
form~\cite{siegman1986}, but here we simplify analysis by taking it to be a
fundamental cosine wave with the same wavevector \keff as the wavefunction:
\begin{align}
\emode = \cos \keff z .
\label{eq:emode_simple}
\end{align}
This simplification is equivalent to taking the Rayleigh range of the cavity
mode to be large. A more complete form is presented in
Appendix~\ref{apx:analytics_full}.

We now begin evaluating the effective atom number, \Neff. We substitute
\eqref{eq:wf_simple} and \eqref{eq:emode_simple} into \eqref{eq:N_eff}
to obtain:
\begin{align}
\Neff = & \int 2 \abs{f_w(z)}^2 \cos^2 \left( \keff z + \sigphase \right) \cos^2(\keff z) dz .
\label{eq:Neff2_simple}
\end{align}
Using our assumption of a small oscillation length scale, $2\pi/\keff \ll w$, we
can approximate the cosine terms by their average value over one period. This is
computed by a simple integral:
\begin{equation}
\begin{split}
  \frac{\keff}{2 \pi}
    \int_{0}^{2 \pi / \keff} & \cos^2 \left(\keff z + \sigphase \right)
                               \cos^2\left(\keff z\right) dz \\
  & = \frac{1}{4} + \frac{\cos 2 \sigphase}{8}.
\end{split}
\end{equation}
We then simplify \eqref{eq:Neff2_simple} as
\begin{equation}
\begin{split}
\Neff & = \left( \frac{1}{2} + \frac{\cos 2 \sigphase}{4} \right) \int \abs{f_w(z)}^2 dz \\
      & = N \left( \frac{1}{2} + \frac{\cos 2 \sigphase}{4} \right) ,
\label{eq:Neff3_simple}
\end{split}
\end{equation}
where, in the last equality, we have used the normalization condition on the
atomic wavefunction envelope, $f_w(z)$. While many simplifications have been
made, this expression is valid to within a few percent when the Rayleigh range
of the cavity mode is much larger than the atomic cloud. We note that it is
independent of the exact form of $f_w(z)$, as long as this envelope varies
slowly on the scale of a wavelength.

Substituting \eqref{eq:Neff3_simple} into \eqref{eq:vrs} yields a simple form
for the shift in cavity resonance due to the presence of atoms. We find:
\begin{align}
\Delta \approx g \sqrt{N \left( \frac{1}{2} + \frac{\cos 2 \sigphase}{4} \right)} .
\label{eq:delta1_simple}
\end{align}
With $2\tsplit$ being the total interferometer interrogation time and
using the common form~\cite{kasevich:1992:mga} $\sigphase = a \keff T^2$, where $a$
is some acceleration being measured, we can find the maximal value of the
sensitivity, $d\Delta/da$:
\begin{equation}
\begin{split}
\left( \frac{d\Delta}{da} \right)_\mathrm{max}
  & \approx \keff T^2 g \sqrt{\frac{2 - \sqrt{3}}{2} N} \\
  & \approx 0.37 \keff T^2 g \sqrt{N}.
\label{eq:sensitivity_simple}
\end{split}
\end{equation}
The numerical factor comes from the maximal slope occurring when $\cos 2
\sigphase = -2+\sqrt{3}$. A more complete form of the sensitivity depends on
both the Rayleigh range of the cavity, $z_R$, as well as the size $w$. Taking
$w$ to be the Thomas-Fermi radius of a \ac{BEC} and defining
$\zRt=z_R/w$, the full form of the sensitivity is
\begin{equation}
\begin{split}
\left( \frac{d\Delta}{da} \right)_\mathrm{max}
  \approx \keff T^2 g \sqrt{\frac{3 N}{2}}
                    & \sqrt{\zRt \arctan\left(1/\zRt\right)} \\
             \times & \sqrt{1-C  -  \sqrt{1-2C}}
\label{eq:sensitivity}
\end{split}
\end{equation}
where the quantity $C$ is defined as
\[
C \equiv \zRt^2
          \frac{\left(1 - \zRt \arctan\left(1/\zRt\right)\right)}
               {\left(\zRt \arctan\left(1/\zRt\right)\right)}.
\]
A full derivation of \eqref{eq:sensitivity} is presented in
Appendix~\ref{apx:analytics_full}. We note that \eqref{eq:sensitivity}
reduces to \eqref{eq:sensitivity_simple} in the limit of large Rayleigh
range, $\zRt \rightarrow \infty$.

The simplified sensitivity of \eqref{eq:sensitivity_simple} can be used
predict experimental parameters that will maximize the interferometer
sensitivity. For a cavity length $L$ and to lowest order noting that
$T \propto L$ and $g \propto
1/\sqrt{L}$, we see that the choice of $L$ is a balance to maximize both the
interferometer time $T$ and
the atom-cavity coupling $g$. In
general, this will favor cavities that are in the near-concentric regime, $L
\approx 2 R$, where $R$ is the cavity mirror radius of curvature. Analysis of
\eqref{eq:sensitivity} reveals this intuition to remain approximately
correct, with minor corrections. A more careful analysis is presented in the
following section.

\section{Sensitivity maximization}
\label{sec:sens_optimization}

We now attempt to maximize the sensitivity of this proposed interferometer to
accelerations. Throughout this section, we will use the more complete form of
the sensitivity \eqref{eq:sensitivity}, as derived in
Appendix~\ref{apx:analytics_full}.

\subsection{Cavity parameters}

A number of factors will limit the accessible parameters used to optimize
\eqref{eq:sensitivity}. In particular, both the cavity length and mirror radius
of curvature will be limited by a number of experimental and theoretical
limitations that are not otherwise accounted for in \eqref{eq:sensitivity}.
These can be grouped into three broad categories: manufacturing limitations,
cavity stability, and strong atom-cavity coupling. Manufacturing constraints
primarily consist of those in making the cavity mirrors: both their overall
diameter and the \ac{ROC} $R$. For a symmetric cavity, stability is given by a
simple geometric relation~\cite{siegman1986} $0 \leq (1-L/R)^2 \leq 1$. Strong
atom-cavity coupling is achieved when the atom-cavity coupling coefficient $g$
satisfies~\cite{raizen:1989:nms, childs1996}
\begin{align}
g \gg \gamma, \kappa ,
\label{eq:strong_g}
\end{align}
where $2\gamma/2\pi=6$~MHz for the D2 line of \rb is the atomic transition
decay rate and $2\kappa$ is the cavity photon decay rate. The latter is given by
\begin{align}
\kappa = \frac{\pi c}{2 L \mathcal{F}} ,
\label{eq:kappa}
% People don't usually cite this formula. One source: colombe2007
\end{align}
where $\mathcal{F}$ is the cavity finesse. With short cavities of modest
finesse, we anticipate $\kappa > \gamma$. Allowing coupling to enter the
intermediate coupling regime, equation~\eqref{eq:strong_g} then sets something
of a lower limit on $g$, giving an upper limit on cavity length $L$ that we can
use when maximizing \eqref{eq:sensitivity}.

For the types of \acp{FFPC} considered here, manufacturing limitations will set
the maximum diameter, \ac{ROC}, and reflectivity of the cavity mirrors. The
mirror diameter should be made as large as possible~\cite{steinmetz2006,
wilzbach2006, hunger2010} to minimize loss from clipping of the cavity mode on
the mirrors.  The length of the cavity will then be limited by this clipping
loss~\cite{hunger2010}, with a longer cavity leading to more clipping loss and
lower finesse. Note that this constraint guarantees stability of the cavity, and
we will thus neglect the stability criterion. We take the clipping loss,
\cliploss, to be
the integral of a 2D Gaussian mode outside the diameter $D$ of the circular
mirrors~\cite{hunger2010}:
\begin{align}
\cliploss = e^{-D^2/2 \sigma^2} ,
\label{eq:clip_loss}
\end{align}
where $\sigma$ is the width of the cavity mode at one of the mirrors. For a
symmetric cavity, this is given by~\cite{siegman1986}
\begin{align}
\sigma = \sqrt{ \frac{L \wlsingle R}{\pi \sqrt{2 L R - L^2}} } .
\end{align}
Clipping losses will reduce the finesse of the cavity, thereby moving away from
the strong coupling regime. In the calculations and simulations that follow, we
account for clipping losses in any calculation of $\kappa$.

\begin{figure}
  \includegraphics[width=0.47\textwidth]{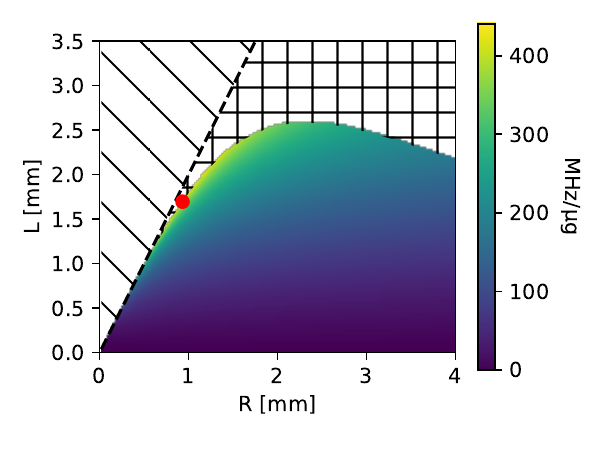}
  \caption[Sensitivity vs. cavity length $L$ \& mirror radius of curvature $R$]{
    \label{fig:sens_theory}
    Example sensitivity (given by \eqref{eq:sensitivity}) for a variety of
    cavity lengths $L$ and mirror radius of curvature $R$. Diagonal hatching
    indicates unstable cavities beyond the concentric limit (dashed line,
    $L=2R$), while cross hatching indicates cavities that fail to meet the
    strong coupling criterion, \eqref{eq:strong_g}. A mirror diameter of
    \SI{100}{\micro \meter} and reflectivity of \SI{99.99}{\percent} is assumed.
    Expansion time is $\tsplit=0.85 L/2 v$, where $v$ is the recoil velocity of
    the atoms.  The red dot shows the compromise between $L$ and $R$ to achieve
    maximum sensitivity.
  }
\end{figure}

Maximizing sensitivity \eqref{eq:sensitivity} while maintaining strong
atom-cavity coupling \eqref{eq:strong_g} is not an analytically tractable
problem, and we approach the problem numerically. We first choose large,
experimentally realizable values for the mirror diameter and reflectivity,
\SI{100}{\micro \meter} and \SI{99.99}{\percent}, respectively. We can then find
the cavity length and mirror radius of curvature that satisfy the
intermediate-to-strong coupling criterion, $g>2\kappa$.
Finally, we plot the sensitivity,
\eqref{eq:sensitivity}, subject to this constraint, against cavity length and
mirror radius. We scale the evolution time as $\tsplit=0.85 L/2 v$, where $v =
\hbar \keff/m$ is the recoil velocity of the atoms and $m$ is the atomic mass of
\rb. A \ac{BEC} with $N=10^4$ atoms and Thomas-Fermi radius
$w=\SI{180}{\micro \meter}$ is used. The result is shown in
Fig.~\ref{fig:sens_theory}.
Assuming interferometer evolution time is expanded to utilize the maximum
wavepacket excursion, the sensitivity generally increases
with cavity length. Sensitivity also increases by approaching the concentric
limit (dashed line in Fig.~\ref{fig:sens_theory}), which increases the
atom-cavity coupling $g$ by reducing the cavity mode volume $V$. The maximal
sensitivity (red dot in Fig.~\ref{fig:sens_theory}) is found at an intermediate
length compromising between these two factors.

The maximum accessible length $L$ and thus sensitivity in
Fig.~\ref{fig:sens_theory} is set by the cavity loss rate via the
strong-coupling criterion. This length can be increased by shrinking the cavity
decay rate $2\kappa$, which is set by a combination of clipping losses, mirror
reflectivities, and cavity length. Once the cavity decay rate is smaller than
the atomic linewidth $2\gamma$, however, the cavity length is limited entirely
by the condition $g>2\gamma$. Increasing the length further at constant $g$
requires moving ever closer to the concentric cavity limit. Approaching this
limit introduces a number of problems, including growing spot size on the cavity
mirrors and a multimodal cavity regime. This, as well as the cavity photon
lifetime~\cite{dovale-alvarez2017} and atom-atom interactions~\cite{grond2010},
will set the ultimate limits of this technique.

In addition to sensitivity and strong coupling, a final consideration is the
ratio of clipping loss \cliploss to losses from transmission and
absorption by the cavity mirrors $\mathcal{L}_\mathrm{m}$. A high value of
$\cliploss/\mathcal{L}_\mathrm{m}$ will lead to a large percentage
of the transmission signal from the cavity being lost to clipping when
experimentally measuring the cavity resonance. We find that the maximum
sensitivity in Fig.~\ref{fig:sens_theory} has a high ratio
$\cliploss/\mathcal{L}_\mathrm{m}=11$, which is undesirable. The
maximum sensitivity in Fig.~\ref{fig:sens_theory} is found at approximately
$L=\SI{1.70}{\milli \meter}$ and $R=\SI{0.93}{\milli \meter}$. We therefore
adjust values slightly so the clipping loss is approximately equal to mirror
losses. In the following sections, we use values of $L=\SI{1.65}{\milli
\meter}$, $R=\SI{1.00}{\milli \meter}$, mirror diameter \SI{100}{\micro \meter},
and reflectivity of \SI{99.99}{\percent}. This set of values satisfies the
strong coupling criterion and has
$\cliploss/\mathcal{L}_\mathrm{m}=0.9$.

\subsection{Atomic Distribution}

Atom trap parameters will also affect the sensitivity of the technique presented
in this paper, but in a way that is simpler to analyze than for cavity
parameters.  Trap frequencies do not
appear in the strong coupling criterion of \eqref{eq:strong_g} and will only
impact the cavity resonance shift $\Delta$ through the evaluation of the
integral for \Neff from \eqref{eq:N_eff}.
Thus, the choice of longitudinal and transverse trap frequencies will be a
compromise in order to maximize the density of the atom cloud within the
somewhat uniform intensities of the mode volume of the cavity, parameterized by
the beam waist and Rayleigh range of the cavity mode.
Finally, atom number $N$ will increase $\Delta$ as $\Delta \sim
\sqrt{N}$, generally leading to higher sensitivities for larger $N$. This effect
will eventually be balanced by a larger \ac{BEC} length $w$ and more pronounced
atom-atom interactions as $N$ is increased. The former will tend to decrease the
sensitivity of the interferometer from the dependency of \eqref{eq:sensitivity}
on $w$, while the latter will additionally shorten
the amount of time in which fringes are visible when the two packets recombine
(see Appendix~\ref{apx:phase_errors}). Simulations of the cavity parameters used
here suggest that sensitivity continues to increase through $N=10^5$ atoms,
larger than many experimental realizations of \ac{BEC}.
Here we
will present results using $N=1000$ atoms, representing a compromise between
sensitivity and ease of measurement in an experimental setting.

\section{Methods}
\label{sec:methods}

\begin{figure}
  \includegraphics[width=0.47\textwidth]{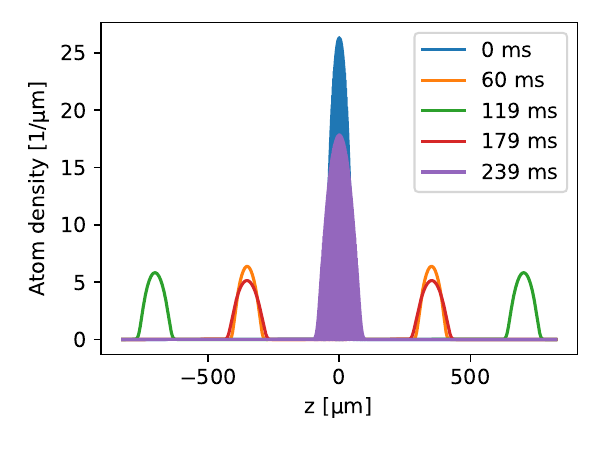}
  \caption[Evolution of simulated intra-cavity matter-wave interferometer]{
    \label{fig:example_evolution}
    Example evolution of simulated atoms. A single packet of atoms is split in
    two and allowed to evolve for time $\tsplit=\SI{112}{\milli \second}$. It is
    then reflected and evolved for another time \tsplit. The atoms then
    recombine at the center of the cavity. When the two packets overlap, the
    density is modulated by a fast-oscillating cosine, reflecting interference
    between the counterpropagating packets. Legend gives evolution time.
  }
\end{figure}

We evaluate the efficacy of our technique via numerical simulation of a 1D
\ac{GPE}~\cite{bao2003}. A spatial grid of \SI{10}{\nano \meter}
is used with a simulation time step of \SI{16}{\micro \second}. A total
of $N=10^4$ atoms are prepared in the ground state of an elongated harmonic trap
via imaginary time evolution. The harmonic trap has frequency $\omega_\|=2\pi
\times \SI{1}{\hertz}$ along the cavity axis and $\omega_\perp=2\pi \times
\SI{100}{\hertz}$ in the transverse directions. A Bragg scattering pulse is then
instantaneously applied to the wavefunction, splitting it into equal populations
with momenta $\pm \hbar \keff$, and the longitudinal trap is quickly ramped off.
The atoms are allowed to expand in 1D for a time \tsplit before another
instantaneous Bragg pulse is applied. This pulse applies a momentum kick of $\pm
2 \hbar \keff$, effectively reversing the center of mass motion of each wave
packet. The atoms are once again allowed to freely evolve until they fully
overlap. Atom-atom interactions cause this time to be slightly longer than the
ideal time \tsplit after the mirror pulse. An example simulated atom evolution
is shown in Fig.~\ref{fig:example_evolution}.

The overlap of the atomic wavefunction
with an optical cavity mode is recorded throughout the simulation.
The cavity mode is assumed to be of the
same form as \eqref{eq:emode}. As in Appendix~\ref{apx:analytics_full}, the
atomic wavefunction is taken to be small in the transverse direction, and the
transverse direction is neglected in computing overlap between the atomic
wavefunction and cavity mode. Intractivity intensity from light probing the
cavity resonance is assumed to be low, and any effects of the resonant cavity
light on the motion of the atoms is neglected.

\begin{figure}
  \includegraphics[width=0.47\textwidth]{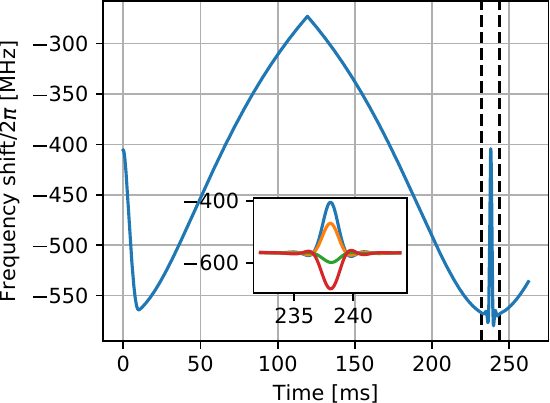}
  \caption[Simulated evolution of cavity resonant frequency]{
    \label{fig:overlap}
    Example evolution of the cavity resonant frequency throughout the
    simulation. Sharp changes are seen in the resonance when the two moving
    atomic packets overlap, around times $0$ and $2\tsplit$. A slower change in
    the resonance reflects motion of the away from and back towards the center
    of the cavity, where the interaction is strongest. Inset: zoom in near the
    end of the interferometry sequence, $t=2\tsplit$ with accelerations of
    \SI{0.0}{\micro g} (blue), \SI{0.4}{\micro g} (orange), \SI{0.85}{\micro g}
    (green), \SI{1.2}{\micro g} (red). These curves overlap at all other times.
  }
\end{figure}

The simulated cavity resonance frequency is plotted over the span of an
interferometry cycle in Fig.~\ref{fig:overlap}. Over time scales of
$\tsplit=\SI{112}{\milli \second}$, the resonance slowly moves from around
\SI{-560}{\mega \hertz} to \SI{-270}{\mega \hertz} and back. These shifts
reflect the center-of-mass motion of the atom packets, as they move to regions
of lower cavity field intensity at time $t=\tsplit$ and back to the center at
time $t=2\tsplit$. Two additional shifts occur over much faster time scales near
$t=0$ and $t=2\tsplit$. These peaks are caused by the density modulations of the
\ac{BEC} when the two packets overlap, and last for roughly \SI{2}{\milli
\second}. This duration could easily be resolved with spectroscopy utilizing a
frequency comb~\cite{long2021}. The second peak, in particular, is the
experimental signal to be measured. The amplitude of this peak depends on the
relative spatial phase between the \ac{BEC} modulation and the cavity mode. The
peak attains a maximum negative amplitude (greater atom shift) when the \ac{BEC}
is perfectly overlapped with the cavity mode, and a maximal negative amplitude
(towards zero atom shift) when the \ac{BEC} is \SI{180}{\degree} out of phase.
When the relative phase is \SI{90}{\degree}, this second peak disappears
entirely.

We call the amplitude of this second peak our signal. We determine the amplitude
by locating the extremal value of the frequency shift after subtracting off a
quadratic background fitted near $t=2 \tsplit$. This background accounts for the
average overlap between the atoms and the cavity mode, in the absence of atomic
fringes. Subtracting the background sets our zero value to be when the atoms are
\SI{90}{\degree} out of phase with the cavity mode. We repeat this background
subtraction and find the extremal value for multiple static accelerations to
analyze the interferometer performance.

\section{Results}
\label{sec:results}

\begin{figure}
  \includegraphics[width=0.47\textwidth]{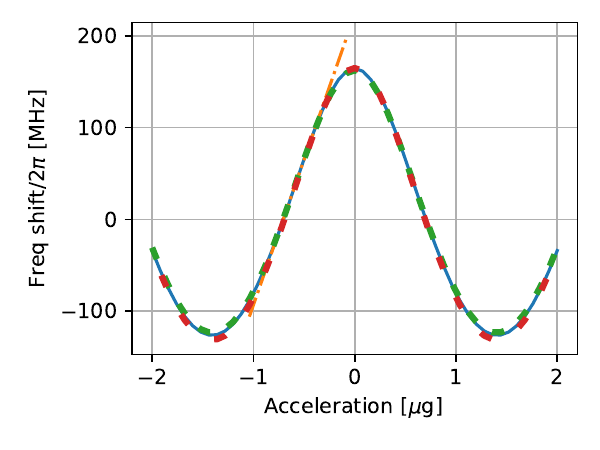}
  \caption[Simulated cavity resonance shift versus applied acceleration]{
    \label{fig:sensitivity}
    Simulated cavity resonance shift versus applied acceleration (solid blue
    line). Zero shift is
    defined relative to the frequency when the atom packets are not overlapping
    (\SI{-570}{\mega \hertz} in Fig.~\ref{fig:overlap}), not the bare cavity
    mode. Maximal sensitivity of the interferometer occurs at the region of
    maximal slope, near where the peak disappears entirely. Dot-dashed line is a
    best fit to this region with slope \SI{317}{\mega \hertz \per \micro g}.
    Bold green and red dashed lines show \eqref{eq:delta1} and
    \eqref{eq:delta1_simple}, respectively with $\theta = a \keff \tsplit^2$,
    $w=\SI{100}{\micro \meter}$, and no free parameters. There is excellent
    agreement between the simulation and analytic theory, even for the simple
    model.
  }
\end{figure}

Our extracted frequency shift amplitude is plotted against external acceleration
(in units of $\mathrm{g}=\SI{9.8}{\meter \per \second \tothe{2}}$) in
Fig.~\ref{fig:sensitivity}. We calculate the sensitivity of the interferometer
by fitting a line to the region of maximal slope, near \SI{-0.9}{\micro g} in
Fig.~\ref{fig:sensitivity}. Note that this is not centered at zero acceleration,
and thus the interferometer must be operated under the effects of a small
external potential energy gradient. For magnetically sensitive atoms, this could
be readily achieved with a small magnetic field gradient. With magnetically
insensitive atoms, the same effect could be had by slightly tilting the
waveguide, introducing a small gravitational potential gradient.

We find a fitted sensitivity of \SI{317}{\mega \hertz \per \micro g}, in good
agreement with a value of \SI{320}{\mega \hertz \per \micro g} computed from
\eqref{eq:sensitivity}. Assuming the cavity resonance shift can be measured to
\SI{1}{\mega \hertz} precision, this gives a single-shot acceleration
sensitivity of \SI{3.2}{\nano g} within this interrogation time of
\SI{239}{\milli \second}. While this sensitivity is far less than
state-of-the-art atom interferometers with interrogation times over
\SI{1}{\second}~\cite{dickerson2013}, our technique features the possibilities
of nondestructive detection~\cite{volz:2011:mis}, repeated measurement on the same cloud of atoms,
and a smaller package than state-of-the-art systems. The sensitivity of this
technique could be further enhanced with longer interrogation times and improved
cavity fabrication. The technique will ultimately be limited by maintaining a
single mode cavity. As the cavity length is increased, it must be pushed ever
closer to the concentric regime to maintain strong coupling, which will
simultaneously bring it closer to the multimode regime. The cavity must remain
single mode so a single cavity resonance can be tracked through the entire
interferometer sequence.

\section{Conclusion}
\label{sec:conclusion}
We have proposed a new guided interferometer technique enhanced by cavity
detection. Based on \ac{GPE} simulations using experimentally realizable parameters,
this technique should be able to achieve high sensitivities with a much smaller
footprint than existing free-fall atom interferometers. The guided design opens
options to incorporate multiple Bragg reflection pulses in order
to more readily scale to longer interrogation times than a free-fall system.
A guided approach additionally allows wavepackets to undergo multiple excursions
through the optical cavity by incorporating further Bragg reflection pulses,
enabling more straightforward scaling to longer interrogation times than a
free-fall system.

\section*{Data availability statement}
Data are not publicly accessible due to organizational public-posting
limitations and the data not being in a sufficiently accessible format.  Data
may be made available upon reasonable request from the authors and subject to
approval by the Air Force Research Laboratory.

\section*{Acknowledgments}
This research was performed while S.F. Taylor held an National Research Council
Research Associateship award at the Air Force Research Laboratory.  This
research was also partially funded by the Air Force Office of Scientific
Research under lab task 22RVCOR017.

%\clearpage

\bibliographystyle{apsrev4-2}
\bibliography{cavity-interferometry}

\clearpage

\appendix

\section{Full sensitivity derivations}
\label{apx:analytics_full}

In this section, we provide a full derivation of \eqref{eq:sensitivity} that
describes sensitivity of our cavity interferometer readout technique, but while
accounting for the full Gaussian fundamental form of the optical cavity mode.
Consider the signal of the interferometer, given by
\eqref{eq:vrs}. The most complicated portion of this equation comes from the
effective atom number calculated by \eqref{eq:N_eff}. To facilitate evaluation
of the integral in \eqref{eq:N_eff} and hence the value of \eqref{eq:vrs},
we turn to a number of approximations. Both the atomic wavefunction
and cavity mode will consist of a fast-oscillating term with period \wlsingle
multiplied by a slowly-varying envelope.
Assuming that that the wavefunction is very small in the transverse directions
($\hat{x}$, $\hat{y}$), with the remaining $\hat{z}$ direction aligned with the
cavity axis,
we write
\begin{align}
\psi(\vec{x}) = \sqrt{2} \delta(x, y) f_w(z) \cos{(\keff z + \sigphase)} ,
\label{eq:wf}
\end{align}
where $\delta(x,y)$ is the Dirac delta function, $f_w(z)$ is an envelope with
characteristic spatial size $w$, and \sigphase is the interferometer phase. We
assume $f_w(z)$ varies slowly on length scales of $1/\keff$, i.e. $ w \gg
1/\keff$, and is normalized to the total atom number $N$. The extra factor of
$\sqrt{2}$ keeps $f_w$ properly normalized when multiplied by a cosine.

The unitless cavity mode can be written as a full Gaussian fundamental
mode~\cite{siegman1986}:
\begin{align}
\emode = \frac{T(x,y) \cos{(\keff z + \gouy(z) + \phisphere{x,y})}}{\sqrt{1+(z/z_R)^2}} .
\label{eq:emode}
\end{align}
Here $T(x,y) = \exp(-r^2/w_0^2)$ is a Gaussian envelope in the transverse
direction, $\gouy(z) = \arctan{(z/z_R)}$ is the Gouy phase, \phisphere{x,y}
represents the wavefront curvature, and $z_R$ is the Rayleigh range. Because we
are assuming the atomic wavefunction is small in the transverse direction, we
only need to know the values $T(0,0)=1$ and $\phisphere{0,0}=0$. The mode volume
$V$ is approximated by setting $\cos^2$ to its average value of $1/2$:
\begin{equation}
\begin{split}
 V & = \int d^2 r \int_{-L/2}^{L/2} dz \abs{\Xi}^2 \\
   & \approx \frac{\pi w_0^2 z_R \arctan(L/2 z_R)}{2}
\label{eq:Vmode}
\end{split}
\end{equation}
where $L$ is the length of the optical cavity.
In the limit $L \ll z_R$, this reduces to the more commonly used form $V \approx
\pi w_0^2 L/4$. We anticipate departing from this limit, however, and will
retain the form of \eqref{eq:Vmode}.

We now begin evaluating the effective atom number, \Neff. We substitute
\eqref{eq:wf} and \eqref{eq:emode} into \eqref{eq:N_eff}. After
performing the integrals over the transverse dimensions and rearranging
slightly, we arrive at the following:
\begin{equation}
\begin{split}
\Neff = & \int \frac{2 \abs{f_w(z)}^2}{1+(z/z_R)^2} \\
& \times \cos^2 \left( \keff z + \sigphase \right) \cos^2{(\keff z + \gouy(z)}) dz .
\end{split}
\label{eq:Neff2}
\end{equation}
We note that the oscillation length scale will be small in most experimental
realizations such that $\wlsingle \ll z_R, w$, where $2\pi/\keff = \wlsingle$. This also means the Gouy
phase is approximately constant over one wavelength. The fast-oscillating cosine
terms can thus be approximated by their average value, which we evaluate as
\begin{align}
\frac{\keff}{2 \pi}\int_{0}^{2 \pi / \keff} \cos^2 \left(\keff z + \sigphase \right) \cos^2{(\keff z + \gouy}) dz .
\end{align}
This integral is readiliy evaluated using trigonometric identities if the Gouy
phase is assumed to be constant. Once the integral is evaluated, we can
explicitly substitute in for the Gouy phase, $\gouy(z) = \arctan{(z/z_R)}$, and
simplify to arrive at the result:
\begin{equation}
\begin{split}
& \Neff = \\
& \int \frac{\abs{f_w(z)}^2}{1+(z/z_R)^2}
       \left(\frac{1}{2}+\frac{1-(z/z_R)^2}{1+(z/z_R)^2}
                         \frac{\cos(2\sigphase)}{4}
      \right) dz.
\label{eq:Neff3}
\end{split}
\end{equation}

This integral can be evaluated analytically for simple forms of the atomic
wavefunction envelope $f_w(z)$, including a form as a Thomas-Fermi inverted parabola
and also another in a Gaussian form. We present both cases here.

\subsection{Thomas-Fermi Distribution of Atoms}\label{apx:thomas-fermi}
For a \ac{BEC} with
Thomas-Fermi radius $w$ normalized to a total atom number $N$:
\begin{equation}
\abs{f_w(z)}^2 = 
\begin{cases} 
      \frac{3 N}{4 w}-\frac{3 N}{4 w^3}z^2 & \abs{z}\leq w \\
      0 & \text{else}
\end{cases}.
\label{eq:Thomas-Fermi-envelope}
\end{equation}
Using \eqref{eq:Thomas-Fermi-envelope}, the integral in \eqref{eq:Neff3}
can be evaluated as
\begin{equation}
\begin{split}
\Neff = \frac{3 N}{4}
  & \biggl[
      \zRt \arctan(1/\zRt) \\
  &   - \biggl(
          \left(1 - \cos(2\sigphase) \right) \\
  &   \hspace{1.5em}
          \times \left(\zRt^2-\zRt^3 \arctan(1/\zRt)\right)
        \biggr)
    \biggr],
\label{eq:Neff_final_quad}
\end{split}
\end{equation}
where we have rescaled the Rayleigh length as $\zRt = z_R/w$.
Equation \eqref{eq:Neff_final_quad} can be considered a higher-order correction to
the simplified form presented in \eqref{eq:Neff3_simple}. The two
equations are equivalent in the limit of large Rayleigh range, $\zRt
\rightarrow \infty$.

Using \eqref{eq:g},~\eqref{eq:Vmode}, and~\eqref{eq:Neff_final_quad},
the cavity resonance shift \eqref{eq:vrs}
can be expressed in a full analytic form as
\begin{equation}
\Delta \approx d_{1,2} \sqrt{\frac{3 k c N \left( A-(1-\cos(2 \sigphase))(\zRt-\zRt^2 A) \right)}{4 \epsilon_0 \hbar \pi w w_0^2 \arctan(L/2 z_R)} } ,
\label{eq:delta1}
\end{equation}
where $z_R = \pi w_0^2 / \wlsingle$, $\zRt = z_R/w$, and $A \equiv \arctan(1/\zRt)$.
Using the common form~\cite{kasevich:1992:mga} $\sigphase = a \keff T^2$, where
$2\tsplit$ is the total interferometer interrogation time and $a$
is some acceleration being measured, we can find the maximal value of the
sensitivity, $d\Delta/da$:
\begin{equation}
\begin{split}
\left( \frac{d\Delta}{da} \right)_\mathrm{max}
  \approx \keff T^2 g \sqrt{\frac{3 N}{2}}
                    & \sqrt{\zRt \arctan\left(1/\zRt\right)} \\
             % the \pm is not correct. inspection of dΔ/da plot shows this
             %\times & \sqrt{1-C \pm \sqrt{1-2C}}
             \times & \sqrt{1-C - \sqrt{1-2C}}
\label{eq:sensitivity_app}
\end{split}
\end{equation}
where the quantity $C$ is defined as
\[
C \equiv \zRt^2
          \frac{\left(1 - \zRt \arctan\left(1/\zRt\right)\right)}
               {\left(\zRt \arctan\left(1/\zRt\right)\right)}.
\]
Equation \eqref{eq:sensitivity_app} is the same result
presented in \eqref{eq:sensitivity} from the main text.
The expressions in square roots in \eqref{eq:sensitivity_app} form a monotonically
increasing function in $\zRt$: a sharp increase at small $\zRt$
quickly levels off and becomes nearly flat when $\zRt > 2$. These terms
then favor a large Rayleigh range, or large waist to the cavity mode. This is at
odds with the atom cavity coupling $g$, which will decrease as $g \sim
1/\sqrt{z_R}$ for large $z_R$. Finally, we note that the interrogation time $T$
is limited by the cavity length $L$, which determines how long the atoms can expand
without running into the cavity mirrors. We expect $T \sim L$. Considering
various compromises that must be made, including one for this competing interest
between $g$ and $T$, maximizing \eqref{eq:sensitivity_app} is best
left as a numerical exercise.

\subsection{Gaussian Distribution of Atoms}\label{apx:gaussian}
These calculations can also be completed for a Gaussian profile of the \ac{BEC}
as described by
\begin{equation}
\abs{f_{w, \mathrm{Gauss}}}^2 = N \exp(-z^2/w^2)/w \sqrt{\pi} .
\end{equation}
Following the same procedure as in Sec.~\ref{apx:thomas-fermi}, we arrive at an effective atom number
\begin{equation}
\begin{split}
N_{\mathrm{eff, Gauss}} = \frac{N \zRt}{2}
  & \biggl[
      \zRt \cos\left(2 \sigphase \right) \\
  & + \biggl(
        \sqrt{\pi} e^{\zRt^2} \mathrm{erfc} \left(\zRt\right) \\
  & \hspace{1.5em}
        \times \left( 1-\zRt^2 \cos 2 \sigphase \right)
      \biggr)
    \biggr] .
\end{split}
\label{eq:Neff_final_gauss}
\end{equation}
Here, as with \eqref{eq:Neff_final_quad}, we take $\zRt = z_R/w$, but
the quantity $w$ now refers to the Gaussian $1/e$ radius of the \ac{BEC}, not
the Thomas-Fermi radius. The maximum sensitivity in the Gaussian case is
\begin{equation}
\begin{split}
& \left( \frac{d\Delta}{da} \right)_\mathrm{max, Gauss} \\
& \approx \keff T^2 g \sqrt{N \zRt} \sqrt{B-\sqrt{B^2-(B \zRt^2 -\zRt)^2}} ,
\end{split}
\label{eq:sensitivity2}
\end{equation}
where we define $B \equiv \sqrt{\pi} e^{\zRt^2} \mathrm{erfc}
(\zRt)$. While the structure of this equation seems very different from
the Thomas-Fermi result in \eqref{eq:sensitivity_app},
the qualitative intuitions given above for
\eqref{eq:sensitivity_app} equally hold for \eqref{eq:sensitivity2}.

\section{Phase errors}
\label{apx:phase_errors}

We now turn to imperfections in the phase of each atom packet. Denoting each
wave packet by the symbol $+$ or $-$, we can write the phase as follows
\begin{align}
%\phi_\pm = \pm (\varphi + \keff z) + \phi_{0,\pm} + \phi_{1,\pm} z + \phi_{2,\pm} z^2 + \mathcal{O}(z^3)
\phi_\pm(z) = \pm (\varphi + \keff z) + \delta\phi_\pm(z)
\end{align}
where $\varphi$ represents the expected phase due to gravity or other
measured force, $\keff z$ is the Bragg motion of the atoms,
and $\delta\phi(z)$ describes the lowest spatial order errors
due to possible experimental imperfections, defined as
\[
\delta\phi(z) \equiv \delta\phi^{(0)} + \beta^{(1)} z + \beta^{(2)} z^2 + \mathcal{O}(z^3).
\]
Defining terms for common-mode error
\[
\delta\phi_c(z) = (\delta\phi_{+}(z) + \delta\phi_{-}(z))/2
\]
and differential error
\[
\delta\phi_d(z) = (\delta\phi_{+}(z) - \delta\phi_{-}(z))/2,
\]
we can examine the scaling of the wavefunction with these phases:
\begin{equation}
\begin{split}
\psi(z) & \sim \exp{i \phi_+(z_1)}+\exp{i \phi_-(z_2)} \\
        & = 2 \exp \bigl(
            i (\delta\phi_c(z) + \beta^{(1)}_d \delta z + 2 \beta^{(2)}_d z \delta z) \bigr) \\
        & \hspace{1em} \times \cos \bigl(
            \varphi + \keff z + \delta\phi_d(z) + \beta^{(1)}_c \delta z
                         + 2 \beta^{(2)}_c z \delta z
          \bigr), \\
\end{split}
\end{equation}
where we have defined the position of cloud ``$+$'' to be $z_1 = z+\delta z$ and
cloud ``$-$'' to be $z_2 = z-\delta z$. We assume the distance between the clouds
$2\delta z$ is small compared to their overall extent, and neglect higher-order
terms in $\delta z$. Noting that only the wavefunction modulus,
$\abs{\psi(z)}^2$, appears in the expression \eqref{eq:N_eff} for $\Neff$, we
can immediately see that the exponential phase term has no effect on the
detection. Within the important cosine term, we note that common-mode phase
errors $\delta\phi_c(z)$ only appear when the two clouds are not perfectly
overlapping (\textit{i.e.}\xspace$\delta z \neq 0$) while differential errors
$\delta\phi_d(z)$ are
present at all times. The latter will limit fringe visibility of this
interferometer in a way that will be analyzed below. Noting that the relative
displacement between the two clouds is proportional to their velocity, $\delta z
= v t$, the common-mode errors $\delta\phi_c(z)$ will reduce the temporal width of
the interferometer signal.

\subsection{Zeroth-order errors}

We first consider phase errors that are constant throughout each of the two
packets, $\delta\phi^{(0)}_c$ and $\delta\phi^{(0)}_d$. The former is a universal phase, and
therefore not experimentally detectable. The latter functions identically to the
signal being measured by the interferometer. Differential phases will generally
be caused by linear potentials, for example from gravitational or magnetic
fields. These can be easily be calibrated out of the interferometer cycle by
applying an opposing bias field, and will generally not be a problem.

\subsection{First-order errors}

First order phase errors, $\beta^{(1)}_c$ and $\beta^{(1)}_d$, represent phases that
change linearly in space, i.e. velocity errors in the two packets. These can be
thought of as a change in the wavelength of the atomic fringes compared to the
cavity mode, which can lead to a loss of contrast when the two are beat
together. Imperfections of this sort could arise from multiple sources,
including improperly configured Bragg light (i.e. initially imparting the wrong
value \keff), atom-atom interactions during separation and recombination of
the wavepackets, and residual trapping potentials. We expect residual trapping to be
the strongest effect. Laser frequency is one of the most easily controlled
experimental parameters, and thus Bragg light should not be an issue. Atom-atom
interactions, meanwhile, will have a relatively small effect on center-of-mass
motion due to the relatively short time that the two wavepackets overlap.
These interactions will have a greater effect on the relative velocity
distribution within each packet, a second-order phase error effect.

We focus in this section on a residual trapping potential. Suppose that the
waveguide does not have a perfectly flat potential, but instead has some
residual quadratic shape with effective trap frequency $\omega_\mathrm{resid}$.
This could be caused by stray magnetic fields or other imperfections in the
waveguide potential. Note that this trap need not be exactly harmonic, but this
is the lowest-order effect that will create a first-order phase error. A
constant or linear residual potential will cause a zeroth-order phase error,
addressed previously. Higher-order imperfections in the longitudinal potential
are expected to be smaller, and so we focus on the harmonic case. We assume a
residual trap, rather than anti-trap, for ease of computation.

Denoting an error in velocity to be $\delta v$, we can write the resulting phase
error as $\beta^{(1)}_d = m \delta v / \hbar$. Equation \eqref{eq:N_eff} will then look
like
\begin{equation}
\begin{split}
\Neff & \sim \int_{-w}^{w} \cos(\keff z) \cos(\keff z+\beta^{(1)}_d z) dz \\
      & \sim \int_{-w}^{w} \cos(\beta^{(1)}_d z) dz ,
\end{split}
\label{eq:N_eff_residphase}
\end{equation}
where $w$ is a characteristic size of the \ac{BEC} (e.g. Thomas-Fermi radius),
the first cosine is the cavity mode, and the second is the atoms. We are here
approximating the cavity by a simple cosine, neglecting Gouy phase and amplitude
variations, and in the second approximation we have neglected a fast-oscillating
term that will integrate to zero. For our signal \eqref{eq:N_eff_residphase} to
be nonzero, we should require $\beta^{(1)}_d w \lesssim \pi/2$, or
\begin{align}
\delta v \lesssim \frac{\pi \hbar}{2 m w} .
\label{eq:com_v_cond}
\end{align}
This condition is valid regardless of whether $\delta v$ is caused by a residual
trap or some other source.

We roughly bound the residual trapping strength $\omega_\mathrm{resid}$ through
a classical estimate of $\delta v$. We represent the \ac{BEC} by a classical
simple harmonic oscillator with frequency $\omega_\mathrm{resid}$. It is
initially at position $0$ with velocity $v_0$. The \ac{BEC} is allowed to
propagate for a time \tsplit (we assume a weak residual trap, $\tsplit < 1/2
\omega_\mathrm{resid}$) before the reflect pulse is applied, instantly adding
$-2v_0$ to the \ac{BEC} velocity. The \ac{BEC} is then allowed to return to the minimum of
the harmonic oscillator, at which point it has velocity $v_f = v_0
\sqrt{5-4\cos(\omega_\mathrm{resid} \tsplit)}$. Using $\delta v \equiv v_f -
v_0$ and $v_0 = 2 \pi \hbar / m \wlsingle$, we can then simplify the condition
in \eqref{eq:com_v_cond} as
\begin{align}
\label{eq:resid_trap_cond0}
v_0 \left( \sqrt{5-4\cos(\omega_\mathrm{resid} \tsplit)} -1 \right) & \lesssim \frac{\wlsingle}{4 w}
\\
\label{eq:resid_trap_cond}
\omega_\mathrm{resid} & \lesssim \sqrt{\frac{\wlsingle}{4 w \tsplit^2}}.
\end{align}
where, in \eqref{eq:resid_trap_cond}, we have taken a Taylor series
expansion in small
$\omega_\mathrm{resid} \tsplit$. Taking values similar to those used elsewhere
in this paper, $w = \SI{50}{\micro \meter}$ and $\tsplit = \SI{100}{\milli
\second}$, we arrive at $\omega_\mathrm{resid} \lesssim 2 \pi \times
\SI{0.1}{\hertz}$. The same condition applies for an anti-trapping field, if the
trap frequency is converted to magnetic field curvature. This is a small, but
possibly achievable, residual trap. The period of such a trap will be comparable
to or larger than the atom lifetime in many experiments, which could make it
difficult to detect or characterize. One would likely make fine adjustments to
the potential shape using the trapping wires until the fringe contrast is
maximized. Even simple trapping wires should be able to cancel out this effect,
causing phase curvature to be the lowest-order uncanceled effect.

\subsection{Second-order errors}

The lowest-order phase error that will not be easily canceled is from the
second-order errors, $\beta^{(2)}_c$ and $\beta^{(2)}_d$. These represent curvature in
the phase of each wave packet, which can also be thought of as a nonuniform
velocity distribution within each packet. This effect arises naturally from
residual trapping energy after releasing the gas from the longitudinal trap.
Phase curvature will also arise from nonidealities, notably including atom-atom
interactions within each packet causing them to expand (for repulsive
interactions). Assuming the two packets are identical, these curvatures should
be identical to each, i.e. entirely contained within $\beta^{(2)}_c$. The primary
effect will thus be temporal narrowing of the signal, not direct loss of fringe
visibility, as discussed previously.

\end{document}